\documentclass[conference]{IEEEtran}
\IEEEoverridecommandlockouts

\usepackage{my-packages}
\usepackage{my-symbols}
\usepackage{my-typography}
\usepackage{balance}

\makeatletter

\begin{document}
\raggedbottom
\title{
  ASAP: A Fused Computation-Communication Collective for Irregular Distributed-Memory Computations
}

\author{
 \IEEEauthorblockN{
   \begin{tabular}{@{}c@{\hspace{6pt}}c@{\hspace{6pt}}c@{\hspace{6pt}}c@{\hspace{6pt}}c@{}}
     Kalsuda Lapborisuth\IEEEauthorrefmark{1}\thanks{\IEEEauthorrefmark{1}These authors contributed equally to this work.} &
     Souvadra Hati\IEEEauthorrefmark{1} &
     Maxim Zhulin &
     Srinivas Aluru &
     Richard Vuduc \\
     \normalsize klapborisuth3@gatech.edu &
     \normalsize souvadrahati@gatech.edu &
     \normalsize mzhulin3@gatech.edu &
     \normalsize aluru@cc.gatech.edu &
     \normalsize richie@cc.gatech.edu
   \end{tabular}
 }
 \IEEEauthorblockA{
   Georgia Institute of Technology\\
   Atlanta, GA, USA
 }
}

\maketitle

\begin{abstract}
Irregular distributed-memory applications commonly require local compute and memory operations before and after a many-to-many exchange.
For such patterns, we propose a novel fused collective communication primitive, AllScatterApply (ASAP).
ASAP exploits fine-grained overlap of local and remote operations, and achieves practical performance through opportunistic message reductions via multilayered message aggregation.
To evaluate ASAP, we test four applications: genomic k-mer counting (KC), connected components (CC),
breadth-first traversal (BFT),
and k-core decomposition (KD).
ASAP achieves 2--5$\times$ speedup over bulk-synchronous parallel (BSP) baselines on KC and 4--12$\times$ on CC on synthetic and real datasets.
The KD results include the first full distributed-memory run on the largest publicly available web-crawl graph (hyperlink2012, 3.5B~vertices, 129B~edges) within 9~minutes, including I/O and graph partitioning.
Similarly, the BFT implementation enables the first full traversal of hyperlink2012 in 77s, using 16k CPU-cores.
\end{abstract}


\acresetall

\section{Introduction} \label{intro}
\afterpage{
\newcommand{\abscodestyle}{\ttfamily\footnotesize}
\newcommand{\absrowgap}{-4.5ex}
\newcommand{\absrowrule}{\noalign{\color{black!15}\hrule height 0.4pt}}
\newlength{\absalgcolwidth}
\setlength{\absalgcolwidth}{0.46\textwidth}

\refstepcounter{algocf}\label{algo:bsp}\edef\bspalgnum{\thealgocf}%
\refstepcounter{algocf}\label{algo:fabsp}\edef\fabspalgnum{\thealgocf}%

\begin{figure*}[!ht]
\centering
\begin{center}
\begin{tabular}{@{}p{\absalgcolwidth}@{\hspace{0.04\textwidth}}p{\absalgcolwidth}@{}}

{\textbf{Algorithm \bspalgnum: \BSP Algorithm using ManyToMany}\par}
&
{\textbf{Algorithm \fabspalgnum: FABSP Algorithm using ASAP}\par}
\\
\absrowrule
\\[\absrowgap]

\begin{lstlisting}[language=Python, basicstyle=\abscodestyle]
def IrregularApp_ManyToMany(Input, Output):
  SendBuf = []
  for item in Input:
    for dst in TargetAddr(item): (*@\label{line:abstract-sidebyside:neighbor-loop}@*)
      SendBuf.add({item, dst})
    if (length(SendBuf) >= Batch):
      Exchange(Output, SendBuf)
  Exchange(Output, SendBuf) # Last batch, if any

  def Exchange(Output, SendBuf):
    Compact(SendBuf)
    RecvBuf = ManyToMany(SendBuf) # Can be nonblocking
    for r in RecvBuf:
      Apply(Output[r.dst], r)
    Empty(SendBuf)
\end{lstlisting}
&
\begin{lstlisting}[language=Python, basicstyle=\abscodestyle]
def IrregularApp_ASAP(Input, Output):
  CommObj = ASAP(Output, Merge(),
                 Receive(), OwnerPE())
  for item in Input:
    for dst in TargetAddr(item):
      CommObj.Push({item, dst})
  CommObj.Done()
  GLOBAL BARRIER

def Merge(A, B):
  if A.dst == B.dst:
    # User defines how ASAP merges two packets

def Receive(Output, A):
  Apply(Output[A.dst], A)
\end{lstlisting}
\\\absrowrule
\\[-3ex]
\end{tabular}
\end{center}
\caption{
  Pseudocodes comparing the implementation of the same irregular application using \MTOM and ASAP.
}
\label{fig:abstract-sidebyside}
\end{figure*}
}
Many distributed-memory irregular workloads employ a common computational pattern:
local compute and memory operations before and after a \MTOM remote-data exchange, where there is unpredictable, data-dependent control flow.
Such an application typically adopts a \BSP strategy~\cite{bspbisseling, bspvaliant} in which it resolves these dependencies locally first and only afterward initiates an efficient, tuned \MTOM collective, as might be available via a high-quality \MPI implementation~\cite{mpi}.

A natural alternative to \BSP collectives is one-sided communication with explicit management of fine-grained messages. 
For example, 
\MPI, OpenSHMEM~\cite{shmem}, and HClibActor~\cite{hclib} offer asynchronous, one-sided put and get operations, while \UPC~\cite{upc2006, zheng2014upc++} offers remote pointers.

One-sided algorithms can outperform their \BSP counterparts, as seen in computational chemistry~\cite{hammondscaling}, genome assembly~\cite{hipmer, kmer}, metagenomics~\cite{metahipmer},  and network analysis~\cite{imm}, to name a few.
\begin{figure}[t]
    \centering 
    \includegraphics[width=0.85\columnwidth]{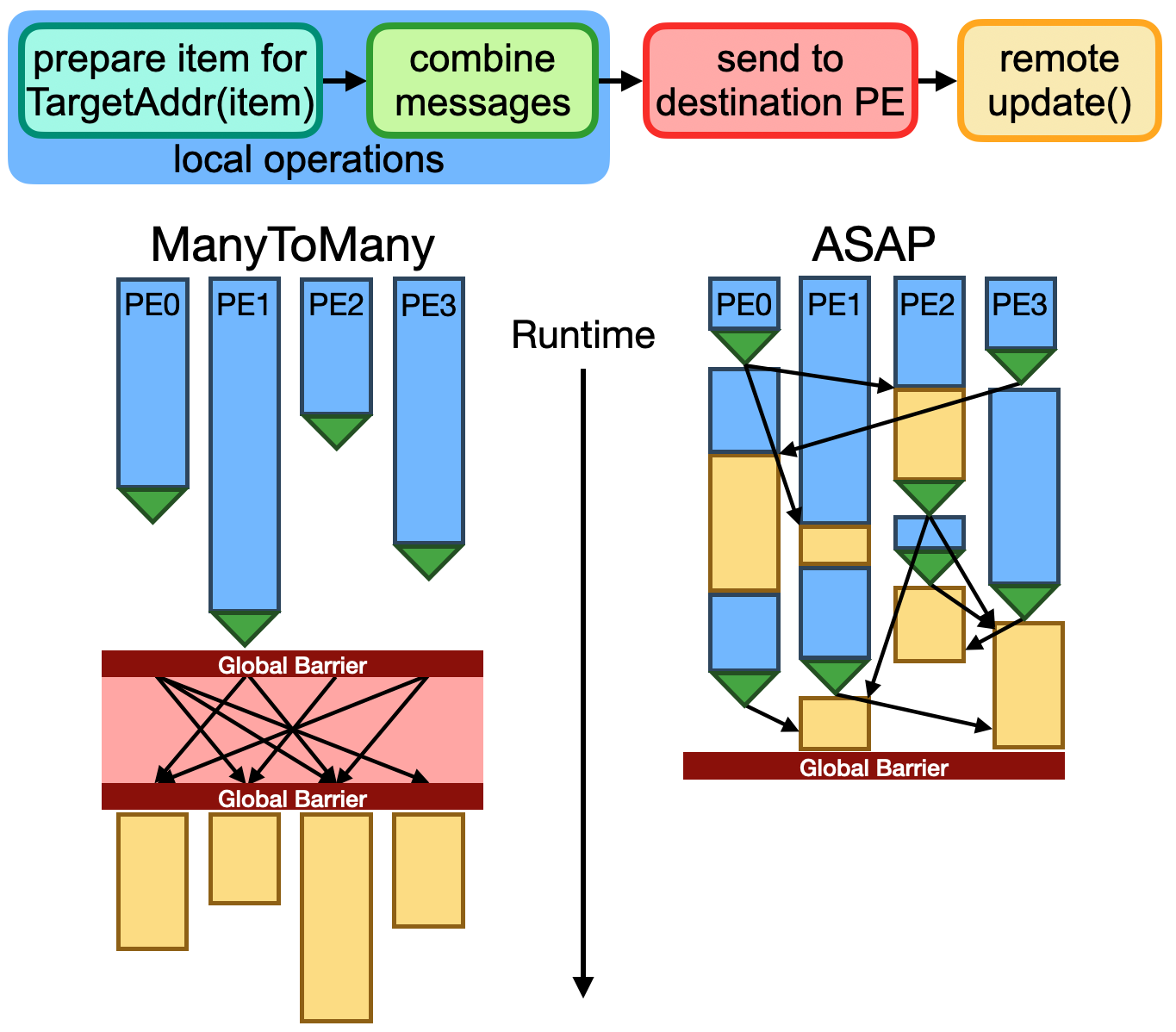}
    \caption{
    Illustration of the basic structure of distributed-memory irregular applications implemented using \MTOM (left) and ASAP (right).
    }
    \label{fig:stages}
\end{figure}
However, attaining practical speedups with asynchronous libraries can be challenging, with \BSP strategies proving more effective unless \emph{significant} optimization and tuning are applied~\cite{hysortk, kmer, spgemm_sc24}.
The challenge, then, is to reduce that burden, ideally attaining the benefits of one-sided communication through some mechanism that
retains much of the simplicity of \BSP-style programming.

To bridge this gap for one common pattern, we propose an abstraction unifying computation and communication, called \MMR, that admits aggressive overlap via one-sided communication while hiding much of the implementation complexity needed to obtain good performance (\Cref{fig:stages}).
Using this primitive, an end-user programmer still writes a \BSP-like program, and synchronizations are made explicit only when an algorithm needs them for correctness~\cite{jocs,hclib}.
\MMR's API separates computation and communication code, and its implementation fuses them to achieve fine-grained computation and remote communication overlap while productively hiding performance-critical optimizations.

\MMR is best viewed as a special collective operation.
As such, it sits \emph{above} low-level asynchronous and one-sided runtimes (e.g., HClibActor, UPC++, MPI-RMA, Charm++, and OpenSHMEM) but \emph{below} application frameworks (e.g., graph-processing systems and genome-analysis tools~\cite{hipmer,metahipmer}).
It does \emph{not} directly replace either layer.
Instead, \MMR adds semantic reduction, packet aggregation, and communication orchestration above the low-level runtimes, without forcing application developers to hand-code and tune such mechanisms.

To evaluate \MMR's efficacy, we designed distributed-memory implementations of four algorithms: \KC, \CC, \BFT, and \KD.
These are compared against \SOTA baselines when available or against our own \emph{strong} \BSP baselines using \MPI collectives, including non-blocking variants where sensible.
Our experiments show that the \MMR-based implementations perform comparably to the \SOTA baselines at smaller numbers of processes and up to 12$\times$ faster at larger scales.
%

These demonstrations include several notable highlights.
(1)~\MMR-based \KC is $2\times$ faster on average than its \SOTA \BSP baseline with non-blocking collectives and hybrid OpenMP+\MPI implementation and falls within $90\%$ of the \SOTA asynchronous algorithm purpose-built for \KC.
(2)~\MMR-\CC is $1.8\times$ faster (geometric mean) than \GluonAsync, a \SOTA bulk-asynchronous graph processing system, even when \emph{ignoring} \GluonAsync's expensive graph partitioning cost.
(3)~Our top-down \MMR-\BFT algorithm is the first to perform a full breadth-first traversal of the \wdc web crawl graph, which has 3.5~billion vertices, 129~billion edges, and 1~billion connected components in $77$ seconds (\cref{tab:hyperlink_perf}) using 16k CPU-cores of \Perlmutter .
(4)~For the same graph, our \MMR-\KD run is the first to complete a \emph{full} distributed-memory \KD, with an end-to-end runtime---including I/O, data partitioning, and computation---in under $9$ minutes.
A full decomposition requires about \qty{3000} iterations, and prior reports stopped well short of this value~\cite{gluonasync, slota16}. 
This demonstration stresses the \emph{latency-sensitive} nature of \KD (as the frontier size becomes very small after the first few iterations and remains that way throughout), and
\MMR also helps avoid prohibitively expensive graph partitioning used in prior load-balancing approaches.

%
\begin{table}[!b]
\centering
\caption{Algorithmic Symbols}
\small
\renewcommand{\arraystretch}{0.85}
\setlength{\tabcolsep}{4pt}
\begin{tabular}{ p{1.25cm} p{6cm} }
\toprule
$\tau$          & Latency cost of remote communication \\
$\mu$           & Bandwidth cost of remote communication \\
$P$             & Number of processors \\
$R(n,m)$        & Set of $n$ genomic reads, each of length $m$ \\
$G(V,E)$        & Graph of $V$ vertices and $E$ edges \\
$G_i(V_i, E_i)$ & $i$-th component/subgraph of $G(V,E)$ \\
$C$             & Number of components in $G(V,E)$ \\
$d_i$           & Diameter of $G_i(V_i,E_i)$ \\
$d_{\max}$      & Diameter of $G(V,E) = \max_{1\leq i \leq C}{\{d_i\}}$ \\
\bottomrule
\end{tabular}
\label{algoterm}
\end{table}
\section{The \MMR Abstraction} \label{collective}
The \MMR abstraction may be understood through two simple examples, expressed in a convention we adopt throughout:
\SPMD style, where each process executes the algorithm with distinct address spaces.

We are interested in the following computational pattern.
Suppose we are given a distributed collection of objects and a neighborhood relation among them.
The input is a subset of these objects, and for each one, we wish to visit its neighboring objects, and apply a function that may mutate each neighbor's state.
An example is one step of a level-synchronous \BFS, where the input is the (distributed) frontier, the neighbor relation is the set of edges, and the function to apply is updating a vertex's level.
The variability in neighborhood sizes and connectivity induces irregular parallelism and communication.
While this pattern includes many graph traversals, it is more general than graph processing, arising in diverse settings such as histogram computations~\cite{hclib}, hash-table construction~\cite{hipmer}, and genome-assembly~\cite{pakman}.

A standard \BSP strategy to parallelize this pattern appears in \cref{algo:bsp}.
Each process first iterates over each \smtextsf{item} of its local \smtextsf{Input}, visiting the \smtextsf{item}'s neighbors and performing computation locally or buffering remote operations in \smtextsf{SendBuf}.
A neighbor object may be local or remote, as determined by its target address \smtextsf{dst}.
The process can then initiate an \smtextsf{Exchange} operation.
This operation may \smtextsf{Compact} the buffer to reduce communication volume of the subsequent, and generally expensive, \MTOM exchange.
After an exchange, the process performs \OPP on its local \smtextsf{Output}.

This pattern's \MTOM incurs the $O(\log P)$ or $O(P)$ synchronizations that are not required by the application itself.
As such, we may perform the \smtextsf{Exchange} periodically in batches of some size \smtextsf{Batch}, partly to help control the communication buffer size but also to allow pipeline parallelism, in instances where \MTOM is allowed to be \emph{nonblocking}.
The \MTOM is expected to be performance-optimal only when the message sizes are sufficiently large.
Hence, the nonblocking \MTOM only provides a \textit{coarse-grained} overlap of bulk-communication and computation steps.
Lastly, additional techniques, such as \OMP-based hybrid parallelism, can help avoid or hide synchronization costs.

Alternatively, we can introduce fine-grained overlap of computation and communication in a way that preserves the simplicity of the pattern by applying the so-called \FABSP model~\cite{jocs,hclib} as illustrated in \cref{algo:fabsp}.
This approach is based on a special communication object, designated \smtextsf{\MMR}.
The user constructs an \smtextsf{\MMR} object, \smtextsf{CommObj}, supplying it with three application-specific functions:
(1) a \receive to be invoked when receiving a remote message; 
(2) a \merge to combine similar messages in an application-specific way; and
(3) an \owner to identify the target processor of an item pushed to the \MMR object.
Where the \BSP algorithm buffers, this \FABSP algorithm \smtextsf{Push}es into \smtextsf{CommObj}.
Calling \smtextsf{CommObj.Done}$()$ signals that no more messages will be sent by the current process, and the \MMR object will guarantee that all the communication and associated operations will be finished before an explicit global barrier.

\section{Basic Architecture of \MMR} \label{asapalgo}

The \MMR architecture appears in \cref{algo:mtomr}.
It uses the \HCLibActor communication runtime library~\cite{hclib} to efficiently route fine-grained message across large numbers of processes.
It also performs low-level message aggregation, in particular by using the Conveyors library~\cite{conv}.
On top of \HCLibActor, our \MMR design adds two features: \emph{temporal windowing} and \emph{packet aggregation}.
These reduce overall communication volume and add further tolerance for load-imbalance.

\begin{algorithm}[!t]
\caption{\MMR Object}
\label{algo:mtomr}
\begin{lstlisting}[language=Python]
class ASAP:
  def Init(D, Merge(), Receive(), OwnerPE()):
    C = ActorObject(D, Receive())  (*@\cite{hclib}@*)
    AppBuf = []; PktBuf = [[] for _ in range(P)]
    BAPPLIM = B1; BPKTLIM = B2 # Tunable parameters

  def Push(Pkt A):
    AppBuf.add(A)
    if length(AppBuf) == BAPPLIM:
      EmptyAppBuffer()

  def Done():
    EmptyAppBuffer()
    EmptyPktBuffer()

  def EmptyAppBuffer():
    Compact(AppBuf, Merge())
    for e in AppBuf:
      p = OwnerPE(e)
      PktBuf[p].add(e)
      if length(PktBuf[p]) == BPKTLIM:
        C.send(PktBuf[p], p)

  def EmptyPktBuffer():
    for p in range(P):
      C.send(PktBuf[p], p)

  def Compact(Buffer, Merge()):
    Sort(Buffer)
    for i in range(length(Buffer) - 1):
      Merge(Buffer[i], Buffer[i + 1])
    Resize(Buffer)
\end{lstlisting}
\end{algorithm}

\textbf{Temporal window for message reduction}.
When the data distribution is highly skewed, an asynchronous runtime system suffer from severe load-imbalance. 
To mitigate that issue, \MMR maintains an application buffer $\bapp$ to store packets ``pushed'' by the application.
$\bapp$ serves as a temporal window over which \MMR can look for similar packets, using the user-defined \merge function, and opportunistically reduce them into single packets before passing them down to the $\bpkt$ buffer.
While similar operations are possible in a purely \BSP system, \MMR does this in a fine-grained fashion interleaved with the rest of the algorithm.

\textbf{Packet aggregation}.
The Conveyors backend adds a \qty{4}{\byte} header to each message.
For workloads like \CC, where messages are only \qty{8}{\byte}, this header increases the communication volume by 1.5$\times$.
The packet buffer $\bpkt$ addresses this problem by seamlessly combining multiple smaller messages destined to the same remote processor into packets of $\approx$ \qty{250}{\byte}, making the header overhead of Conveyors negligible.
In our largest experiment, with 512~nodes / 32k~CPU cores, the memory overhead of this optimization is $\approx$\qty{8}{K\byte} per CPU core, small enough to fit in a modern CPU's L1 cache.

\textbf{Parallel correctness}.
When parallelizing a serial algorithm using \MMR, user must ensure the corresponding \merge and \receive functions are \textit{associative} and \textit{commutative}.
Their associativity ensures that when multiple messages are processed by \MMR, the final state is independent of which subset is first processed by \receive or combined by \merge.
Commutativity ensures that neither the state produced by \receive nor the aggregate produced by \merge depend on message arrival order.


\newcommand{\kccodestyle}{\ttfamily\scriptsize}
\newcommand{\kcrowgap}{-4.5ex}
\newcommand{\kcrowrule}{\noalign{\color{black!15}\hrule height 0.4pt}}
\newlength{\kcalgcolwidth}
\setlength{\kcalgcolwidth}{0.46\textwidth}

\refstepcounter{algocf}\label{algo:bspkc}\edef\bspkcalgnum{\thealgocf}%
\refstepcounter{algocf}\label{algo:fabspkc}\edef\fabspkcalgnum{\thealgocf}%

\begin{figure*}[!t]
\centering
\begin{center}
\begin{tabular}{@{}p{\kcalgcolwidth}@{\hspace{0.04\textwidth}}p{\kcalgcolwidth}@{}}

{\textbf{Algorithm \bspkcalgnum: \kmer Counting using \MTOM}\par}
&
{\textbf{Algorithm \fabspkcalgnum: \kmer Counting using \MMR}\par}
\\
\kcrowrule
\\[\kcrowgap]

\begin{lstlisting}[language=Python, basicstyle=\kccodestyle]
def KmerCounting(R(n,m), k, Batch):
  SendBufVec = [[] for _ in range(P)]
  RecvBuf = []; N = 0
  for i in range(n):
    for j in range(k, m):
      kmer = GenerateKMER(R[i][j], k)
      SendBufVec[OwnerPE(kmer,P)].add(kmer)
      if (N:= N+1) % Batch == 0:
        WAIT() # Barrier for last ManyToMany to finish
        ExchangeKMER(SendBufVec, RecvBuf)
  WAIT()
  return Compact(RecvBuf, Merge())

def ExchangeKMER(SendBufVec, RecvBuf):
  SendBuf = []
  for i in range(P):
    Compact(SendBufVec[i], Merge())
    SendBuf.add(SendBufVec[i])
  RecvBuf = NonBlocking-ManyToMany(SendBuf)  
\end{lstlisting}
&
\begin{lstlisting}[language=Python, basicstyle=\kccodestyle]
def KmerCounting(R(n,m), k):
  RecvBuf = []
  CommObj = ASAP(RecvBuf, Merge(), Receive(), OwnerPE())
  for i in range(n):
    for j in range(k, m):
      kmer = GenerateKMER(R[i][j], k)
      CommObj.Push(Pkt(key=kmer, val=1))
  CommObj.Done()
  GLOBAL BARRIER
  return CommObj.Compact(RecvBuf, Merge())

struct Pkt:
  key  # k-mer in integer encoding
  val  # partial count of key

def Receive(Pkt A, Buffer):
  Buffer.add(A)

def Merge(Pkt A, Pkt B):
  if A.key == B.key: A.val += B.val
  return A
\end{lstlisting}
\\\kcrowrule
\\[-3ex]
\end{tabular}
\end{center}
\caption{
  Distributed-memory \KC algorithms. 
  \Cref{algo:bspkc} uses the same \merge function as that of \Cref{algo:fabspkc}. 
}
\label{fig:kc-sidebyside}
\end{figure*}

\section{Genomics: \kmer Counting} \label{kcalgo}
We consider the \kmer counting (KC) problem in two forms, one based on nonblocking \MTOM and the other on \MMR.
%
The problem of \KC seeks to compute the histogram of all length-$k$ sub-strings, called \kmers, in a collection of biological strings.
The sheer size of biological datasets often makes \KC the primary bottleneck in many genomics applications, accounting for up to $70\%$ of overall execution time~\cite{hysortk,metahipmer}. 
\KC is arguably the most well-studied and optimized distributed-memory algorithm in genomics~\cite{pakman,hipmer,kmer,hysortk,kmerindsc18}, making it a case study with strong baselines.

The \SOTA \BSP algorithm is HySortK~\cite{hysortk}, summarized in \cref{algo:bspkc}.
It distributes the input strings (DNA reads) among processors, then parses through each string, extracts the \kmers using the \GenerateKMER function, and adds them to a buffer.
Once the buffer reaches a certain \Batch size, HySortK executes \ExchangeKMER to globally re-distribute the \kmers.
This global redistribution ensures a given \kmer is counted by only one processor to avoid partial counts.
\ExchangeKMER uses a \emph{nonblocking} \MTOM collective from \MPI to overlap the local computation of the next batch with the communication step.
Once all \kmers are generated and redistributed, HySortK combines the received \kmers and uses a parallel radix-sorting to output the final count of all \kmers.

The same \KC algorithm expressed using \MMR appears in \cref{algo:fabspkc}.
Each processor initializes a \MMR object with \KC-specific \merge, \receive, and \owner functions.
Then it parses its local strings and pushes each extracted \kmer directly into the \MMR object via \smtextsf{CommObj.Push} operation. 
\MMR handles routing each \kmer to its owner processor and invoking \receive upon arrival, all before the global barrier, eliminating the need for explicit batch management.
In \BSP \KC, batch sizes commonly reach tens of \si{\giga\byte} to achieve optimal performance, whereas \MMR's internal buffers require only a few \si{\mega\byte}, significantly reducing memory overheads.

\section{Graph Algorithms} \label{lpalgo}
Graph computations often fit the \MMR pattern, and we offer three examples:
\CC, \BFT, and \KD.
Their \merge and \receive functions have varying complexity, showing \MMR's expressibility.
They also span complementary performance regimes---\CC and \BFT are bandwidth-bound, while \KD is latency-bound---conveying the breadth of \MMR's applicability.

\begin{algorithm}[h!]
\caption{Vertex-Centric Graph Algorithms}
\label{alg:LP}
\begin{lstlisting}[language=Python]
def VertexCentric(G(V,E,S)):
  Setup(G) (*@\label{alg:vc-template:setup}@*)
  while True:
    Snext = NeighborUpdate(G(V,E,S)) (*@\label{alg:vc-template:snext}@*)
    CheckConvergence()
    if Snext == S: break
    S = Snext

def NeighborUpdate(G(V,E,S)):
  CommObj = ASAP({V, S}, Merge(), Receive(), OwnerPE()) (*@\label{alg:vc-template:asap}@*)
  for v in V:
    for u in Nbr(v):
      Pkt T = Query(u, S[v]) (*@\label{alg:vc-template:query}@*)
      CommObj.Push(T)
  CommObj.Done()
  GLOBAL BARRIER  (*@\label{alg:vc-template:barrier}@*)
  return S
\end{lstlisting}
\end{algorithm}

\subsection{\MMR Implementation}
\CC, \BFT, and \KD can be instantiated in \MMR via the \VC graph algorithm template of~\Cref{alg:LP}.
The state of each vertex is initialized by the \setup function (line~\ref{alg:vc-template:setup}). 
Next, each vertex uses \query to gather necessary information (line~\ref{alg:vc-template:query}), which is \textit{asynchronously} sent to its (likely distributed) neighbors.
Those neighbors update their state on message receipt using the \MMR object (line~\ref{alg:vc-template:asap}) per the user-specified \receive function.
After the \textit{global barrier} (line~\ref{alg:vc-template:barrier}), all vertices have their states updated in the array \smtextsf{Snext} (line~\ref{alg:vc-template:snext}), which becomes the input for the next iteration. 
\textbf{Execution policy and correctness}.
While each iteration uses asynchronous communication, the overall execution employs a \textit{synchronous execution policy}~\cite{pregel}, where a global barrier ensures all the communication of one iteration is finished before the next begins.
All \merge and \receive functions instantiated for \CC, \BFT, and \KD algorithms are associative and commutative.
Parallel correctness then follows that of \MMR.
A head-to-head comparison against a \BSP-style \MPI baseline further reveals the net effect of fusion and asynchrony.
%
\newcommand{\vccodestyle}{\ttfamily\scriptsize}  
\newcommand{\rowgap}{-4.5ex}  
\newcommand{\rowrule}{\noalign{\color{black!15}\hrule height 0.4pt}}
\newlength{\vcalgcolwidth}
\setlength{\vcalgcolwidth}{0.30\textwidth}

\refstepcounter{algocf}\label{alg:actorcc}\edef\ccalgnum{\thealgocf}%
\refstepcounter{algocf}\label{algo:actorbft}\edef\bftalgnum{\thealgocf}%
\refstepcounter{algocf}\label{alg:actkcore}\edef\kdalgnum{\thealgocf}%

\begin{figure*}[!t]
\centering
\begin{center}
\begin{tabular}{@{}p{\vcalgcolwidth}@{\hspace{0.03\textwidth}}p{\vcalgcolwidth}@{\hspace{0.03\textwidth}}p{\vcalgcolwidth}@{}}

{\textbf{Algorithm \ccalgnum: \MMR \CC}\par}
&
{\textbf{Algorithm \bftalgnum: \MMR \BFT}\par}
&
{\textbf{Algorithm \kdalgnum: \MMR \KD}\par}
\\
\rowrule
\\[\rowgap]
\begin{lstlisting}[language=Python, basicstyle=\vccodestyle]
struct Pkt:
  NewID  # CC-ID to propagate
  Dst    # Destination Vertex
\end{lstlisting}
&
\begin{lstlisting}[language=Python, basicstyle=\vccodestyle]
struct Pkt:
  NewID  # CC-ID to propagate
  Lvl    # BFS level information
  Dst    # Destination Vertex
\end{lstlisting}
&
\begin{lstlisting}[language=Python, basicstyle=\vccodestyle]
struct Pkt:
  Prv   # Previous core estimate  - 1
  Nxt   # Current core estimate   - 2
  Dst   # Destination Vertex      - 3
  Count # |Packets| with same 1, 2, 3
\end{lstlisting}
\\
\rowrule
\\[\rowgap]
\begin{lstlisting}[language=Python, basicstyle=\vccodestyle]
def Setup(G(V, E, ID)):
  for v in V:
    ID[v] = v
\end{lstlisting}
&
\begin{lstlisting}[language=Python, basicstyle=\vccodestyle]
def Setup(G(V, E, IDLVL)):
  for v in V:
    IDLVL[v] = (v, 0)
\end{lstlisting}
&
\begin{lstlisting}[language=Python, basicstyle=\vccodestyle]
def Setup(G(V, E, HIST)):
  for v in V:
    est = length(Nbr(v))
    HIST[v].core = est
    for i in range(est):
      HIST[v][i] = est
\end{lstlisting}
\\
\rowrule
\\[\rowgap]
\begin{lstlisting}[language=Python, basicstyle=\vccodestyle]
def Query(u, ccid):
  return Pkt(
    NewID=ccid,
    Dst=u
  )
\end{lstlisting}
&
\begin{lstlisting}[language=Python, basicstyle=\vccodestyle]
def Query(u, idlvl):
  return Pkt(
    NewID=idlvl.first,
    Lvl=idlvl.second,
    Dst=u
  )
\end{lstlisting}
&
\begin{lstlisting}[language=Python, basicstyle=\vccodestyle]
def Query(u, hist):
  C = hist.core
  T = Pkt(Prv=C, Dst=u, Count=1)
  while C > 1 and hist[C] < C: C -= 1
  hist.core = T.Nxt = C
  return T
\end{lstlisting}
\\
\rowrule
\\[\rowgap]
\begin{lstlisting}[language=Python, basicstyle=\vccodestyle]
def Receive(Pkt A, G(V,E,ID)):
  ID[A.Dst] = min(
    A.NewID, ID[A.Dst]
  )
\end{lstlisting}
&
\begin{lstlisting}[language=Python, basicstyle=\vccodestyle]
def Receive(Pkt A, G(V,E,IDLVL)):
  u = A.Dst; n = A.NewID
  c = IDLVL[u].first
  if n < c: IDLVL[u] = (n, A.Lvl+1)
\end{lstlisting}
&
\begin{lstlisting}[language=Python, basicstyle=\vccodestyle]
def Receive(Pkt A, G(V,E,HIST)):
  hist = HIST[A.Dst]
  for i in range(A.Nxt,A.Prv):
    hist[i] -= A.Count
\end{lstlisting}
\\
\rowrule
\\[\rowgap]
\begin{lstlisting}[language=Python, basicstyle=\vccodestyle]
def Merge(Pkt A, Pkt B):
  if A.Dst == B.Dst:
    A.NewID = min(A.NewID, B.NewID)
  return A
\end{lstlisting}
&
\begin{lstlisting}[language=Python, basicstyle=\vccodestyle]
def Merge(Pkt A, Pkt B):
  if A.Dst == B.Dst:
    if A.NewID < B.NewID: return A
    else return B
\end{lstlisting}
&
\begin{lstlisting}[language=Python, basicstyle=\vccodestyle]
def Merge(Pkt A, Pkt B):
  if (A.Dst == B.Dst and
  A.Prv == B.Prv and A.Nxt == B.Nxt):
    A.Count += B.Count
  return A
\end{lstlisting}
\\\rowrule
\\[-3ex]
\end{tabular}
\end{center}
\caption{
  Side-by-side comparison of the four user-defined functions (\setup, \query, \receive, \merge) for \CC, \BFT, and \KD.
  Each algorithm implemented as an instantiation of~\Cref{alg:LP} using the \MMR primitive.
}
\label{fig:algos-sidebyside}
\end{figure*}

\subsection{Graph Algorithm 1: Connected Components} \label{CC}
%
The problem of \CC is to find the number of connected subgraphs in a graph.
The \SOTA algorithms for short-diameter, scale-free graphs are \ParConnect~\cite{parconnect} 
and \LACC~\cite{lacc}. 
\ParConnect adaptively switches between \BFS and a sorting-based approach to the Shiloach and Vishkin (SV) algorithm~\cite{SV}. 
\LACC implements the Awerbuch-Shiloach~(AS) algorithm, a modified SV algorithm, using distributed linear algebra primitives in the Combinatorial~BLAS (CombBLAS).

Both algorithms communicate vertex labels with neighbors in each iteration for two primary operations:
(1) \emph{hooking}, which propagates labels across connected components, and 
(2) \emph{shortcutting}, which uses pointer jumping to accelerate convergence. 
\ParConnect and \LACC perform communication using sorting and linear algebra primitive respectively.
However, both approaches require a large number of synchronizations.
Each sort in \ParConnect incurs $O(\log^2 P)$ \MTOM calls. 
CombBLAS forms a $\sqrt P \times \sqrt P$ processor grid to perform distributed sparse-matrix vector multiplication within each superstep, requiring $O\left( \sqrt P \log P \right)$ synchronizations.

Our \CC algorithm instantiates the \VC template in~\Cref{alg:LP} using the hooking operation, with the application-specific functions shown in~\Cref{alg:actorcc}.
In each iteration, all vertices adopt the smallest partition ID found among its neighbors, if it is smaller than its current partition ID.
The \receive function performs a $\min$ of received partition ID and the old partition ID of the receiving processor to get its updated partition ID for next iteration.
Whenever we detect two packets with the same destination vertex, \merge combines those two packets into a single packet with the minimum of their \smtextsf{NewID} values.
This process reduces the number of messages over the interconnect in an asynchronous fashion without losing any information necessary for the termination of the algorithm.
\subsection{Graph Algorithm 2: Breadth First Traversal}\label{BFT}
Many graph problems, like triangle counting~\cite{BFSTC}, graph compression~\cite{BFSCompress}, and sparse matrix bandwidth reduction~\cite{CuthillMcKee}, depend on computing a breadth-first traversal order of \textit{all vertices}.
Direction-optimizing \BFS, despite being work-optimal for this, faces challenges on big distributed-memory machines.

Consider a graph $G(V,E)$ with $C$ connected components, distributed over $P$ processors connected via a hypercube interconnect. 
Let subgraph $G_i(V_i,E_i)$ be the $i$-th component of this graph with diameter $d_i$. 
Traversing all vertices of $G$ in a breadth-first order using parallel \BFS incurs the runtime cost (see \cref{algoterm} for symbols):
\begin{align}
    T_{\text{BFS}}  &= \mathbb{O}\left( \textstyle\sum_{i=1}^{C}\left[ \tau \log{P} \cdot d_i + \mu \log{P} \cdot \left( V_i + E_i \right) \right] \right) \notag \\
                    &= \mathbb{O}\left( \tau \log{P} \cdot \textstyle\sum_{i=1}^{C}{d_i} + \mu \log{P} \cdot \left( V + E\right) \right). \label{eq:bfs}
\end{align}

Real-world graphs typically contain many components, making $\sum_{i=1}^{C}{d_i}$ a massive overhead in practice.
For example, graphs in the SNAP datasets~\cite{snapnets} average about \num{1000} components, and some graphs (e.g., web-Google~\cite{web-google}) have over \num{40000}. 
The option of running \MSBFS~\cite{MSBFS} cannot improve this runtime by overlapping synchronizations across concurrent \BFS, because it requires pre-selecting a source in each component using \CC algorithms.
It also cannot share computation across each \BFS instances exploring different components.

\textbf{Parallel \BFT algorithm}.
We may instead consider a new algorithm for \BFT, based on \LP, that simultaneously traverses all connected components of an unweighted, undirected graph in a breadth-first manner.
\LP iteratively updates each vertex's label to the smallest label among its neighbors until all vertices within each connected component share the same label.
The edge through which a vertex receives its label implicitly defines a tree rooted at the vertex that shares its ID with the label. 
The level of each vertex in this tree is its shortest path distance from the root.

Like \CC, \BFT is natural to express using \MMR, thereby providing a quick path to attain a potentially high-performance implementation, shown in \Cref{algo:actorbft}.
Its functions resemble \CC's but add a level value to each packet to assign vertices to levels, similar to top-down \BFS.
\merge combines two packets, selecting the one with the minimum \smtextsf{NewID}.
\receive checks whether the incoming vertex's partition ID is smaller than the current one.
If so, the ID is updated with its level set to one greater than that of the received packet.

The worst-case parallel runtime of this top-down \BFT is
\begin{align}
    T_{\text{BFT}} &= \mathbb{O}\left( \tau \log{P} \cdot \max_{1\leq i \leq C}{d_i} + \mu \log{P} \cdot \max_{1\leq i \leq C}{d_i} \cdot \left( V + E \right) \right) \notag \\
                   &= \mathbb{O}\left(  \tau \log{P} \cdot d_{\max} + \mu \log{P} \left(V + E \right) \cdot d_{\max} \right). \label{eq:bft} 
\end{align}
Most real-world low-diameter graphs have high numbers of components where $d_{\max} \ll \sum_{i=1}^{C}{d_i}$. 
Practically all supercomputers exhibit $\mu \ll \tau$ by at least three orders of magnitude. 
Comparing~\cref{eq:bfs} and~\cref{eq:bft}, the top-down \BFT significantly reduces the latency term at the cost of increased communication volume relative to parallel \BFS.
Our experiments confirm that the latency term indeed dominates for such graphs.
\subsection{Graph Algorithm 3: $k$-core Decomposition} \label{kcore}
A {\KCORE} is a maximal subgraph where every vertex has degree $\geq k$. 
A \KD algorithm outputs each vertex's \emph{coreness}, i.e., the highest $k$ for which it belongs to a \KCORE.
%
Our \FABSP and \BSP \KD algorithms follow Montresor et al.~\cite{kcore}, initializing each vertex's \KCORE estimate to its own degree.
In each iteration, every vertex exchanges its estimate with its neighbors, then takes the largest $i$ such that at least $i$ neighbors have estimates $\geq i$, repeating until convergence.

\BSP \KD forces all vertices of the graph to construct and query a histogram in each iteration and so must wait for \MTOM from the previous iteration to complete~\cite{kcore}. 
To achieve overlap, we adopted the \FABSP strategy in~\Cref{alg:actkcore}. 
There, each vertex initializes a histogram object once.
The \MMR primitive updates the vertex-specific histogram object when a message is received.
A vertex queries this histogram before sending its next \KCORE estimate to its neighbors.
This approach seamlessly overlaps memory operations with communication and shows how versatile \MMR can be for any commutative semigroup structures.
%

\section{Experiments And Analysis} \label{experiment}
We conducted our experiments on two systems, \Phoenix at \GT and NERSC \Perlmutter at \LBL.
\Phoenix nodes have 24-core dual-socket Intel Xeon Gold 6226 CPUs, 192 GB memory, and Infiniband 100HDR \NIC.
Its software stack included Python/3.12.5 OpenMPI/4.1.5, MVAPICH2/2.3.7, OpenSHMEM/4.1.5, and GCC/12.3.0.
\Perlmutter has dual-socket AMD EPYC 7763 (Milan) CPUs, 512 GB memory, HPE Slingshot 11 \NIC.
Its software stack includes Python/3.6.15, OpenMPI/5.0.7, Cray-OpenSHMEMX/
\newline 
11.5.7, Cray-PMI/6.1.9, and GCC/13.2.1.
All systems were compiled using GCC with \smtextsf{-O3} flag.
We validated the correctness of the \MMR-based algorithms by comparing their outputs with those of the \BSP and/or serial baselines.\footnote{The code is publicly available at\newline\url{https://github.com/Souvadra/AllScatterApply}.}
%

\Cref{datasets} summarizes the datasets used in our experiments.
Real genomes are sourced from the NCBI SRA database~\cite{ncbi}, graphs from the SuiteSparse matrix collection~\cite{suitesparse}, and the web-crawl graph \wdc from~\cite{wdc}.
First, we use RMAT graphs of various scales to evaluate weak scaling.
We also constructed \GRMAT graph of various sizes. 
A \GRMAT graph of scale-$X$ and cc-$Y$ consists of exactly $2^{Y}$ equally sized connected components, where each is an RMAT graph of scale-$(X-Y)$.
\GRMAT graphs are processed to exclude any trivial components (e.g., isolated edges).
Graphs are symmetrized before processing.

\subsection{Data Partitioning}
We use \textbf{cyclic partitioning} of the generated \kmers and input graph vertices for all four \MMR-based algorithms, and include that time as part of the end-to-end runtime.
Finding the best data partitioning is specific to a target application and beyond of the scope of our work.
Instead, we use the temporal message reduction window of \MMR to tolerate load imbalances posed by cyclic partitioning.
This choice reflects the overhead of more complex partitioning schemes.
For instance, Gill et al. report partitioning of the \wdc graph taking up to $1.8$ hours using $256$ nodes ($\approx70k$ threads) of Stampede2~\cite{gill2018,stampede2}.
This time is roughly $300\times$ the cost of running their own \CC~\cite{gluonasync}.
Amortizing this cost would require the same graph to be processed hundreds or thousands of times, which is not typical of our graph workloads.
Similarly, \kmer counting is rarely performed more than once per assembly pipeline~\cite{pakman,hipmer}.
Thus, a cheap partitioner seems preferable.

\begin{table}
\centering
\caption{Datasets \\ \footnotesize D = directed, U = undirected}
\small
\renewcommand{\arraystretch}{0.85}
\setlength{\tabcolsep}{4pt}
\begin{tabularx}{\linewidth}{@{}l l l l X@{}}
\toprule
    Graph & Vertices ($n$) & Edges ($m$) & Type & Source \\
\midrule
    twitter7           & 41.65 M   & 1.47 B   & D & \cite{suitesparse} \\ 
    com-Friendster     & 65.60 M   & 3.61 B   & U & \cite{suitesparse} \\
    GAP-kron           & 134.22 M  & 4.22 B   & U & \cite{suitesparse} \\ 
    GAP-urand          & 134.22 M  & 4.29 B   & U & \cite{suitesparse} \\
    AGATHA-2015        & 183.96 M  & 11.58 B  & U & \cite{suitesparse} \\ 
    hyperlink2012      & 3.56 B    & 128.74 B & D & \cite{wdc}  \\ 
\midrule
    RMAT & $2^{23}$--$2^{30}$ & $2^{27}$--$2^{34}$ & D & \\
\midrule
    gRMAT(s24, cc8)  & 16.76 M  & 232.8 M & D & \\
    gRMAT(s25, cc9)  & 33.53 M  & 465.6 M & D & \\
    gRMAT(s26, cc10) & 67.05 M  & 931.1 M & D & \\
    gRMAT(s27, cc11) & 134.10 M & 1.9 B   & D & \\
    gRMAT(s28, cc12) & 268.21 M & 3.7 B   & D & \\
\midrule
    Genome & Reads ($n$) & Length ($m$) & Size & Name \\
\midrule
    SRR25743144 & 139,993,564 & 151 & 59.0 GB  & \mbox{\textit{P. sinus}}  \\
    SRR7443702  & 141,903,420 & 125 & 45.0 GB  & \textit{Ambystoma} \\
    SRR28206931 & 263,469,656 & 149 & 95.0 GB  & \textit{Human}  \\
    SRR29871703 & 345,818,242 & 150 & 145.0 GB & \textit{Wheat} \\
\bottomrule
\end{tabularx}
\label{datasets}
\end{table}


%
\subsection{Baselines and Comparison Scope}
We made a best-effort to use strong baselines.
For graphs, we emphasize that \MMR is a general-purpose communication primitive, not a specialized graph processing system like Pregel~\cite{pregel}, Gemini~\cite{Gemini}, or \GluonAsync~\cite{gluonasync}.
Such graph systems could, nevertheless, adopt \MMR as a communication backend---since \MMR operates at a lower level of abstraction---and thereby benefit from its asynchronous messaging and temporal message compaction capabilities.
Among graph processors, \GluonAsync's bulk-asynchronous execution model is the closest to our work, and we include its \CC algorithm in our testing.
%
To show the end-to-end benefit of \MMR, we compare \MMR-based implementations against independently reproducible, open-source \SOTA baselines for each workload, optimized for their runtime systems and communication patterns, as described below.

\subsubsection{\kmer Counting}
We use two open-source baselines for \KC: \DAKC~\cite{kmer} and \HySortK~\cite{hysortk}.
\DAKC is a fully asynchronous \KC algorithm implemented using HClib Actor~\cite{jocs} that uses fine-grained one-sided messages to minimize number of synchronizations among processors.
It also includes low-level tuning not present in our implementation, allowing us to see how much of its performance we can recover.
\HySortK is a \BSP baseline using hybrid \MPI+\OMP parallelism with \textbf{non-blocking} communication collectives.
For \HySortK, we report each datapoint's best runtime across \MPI rank / \OMP thread configurations.
\subsubsection{Connected Components}
We considered five open-source \CC baselines:
\ParConnect\cite{parconnect},
\FastSV\cite{fastsv},
\GluonAsync\cite{gluonasync}
\Components\cite{components}, and
\LACC\cite{lacc}.
We excluded \Components since it reported no speedup over \LACC and \ParConnect on scale-free graphs.
We could not find open-source code for \FastSV, and note that \Components~\cite{components}, published most recently, also omits it from its benchmarks.
We thus use \LACC, \GluonAsync, and \ParConnect as the representative \CC baselines; \GluonAsync's expensive serial graph preprocessing is excluded from our measurements.

\textbf{Our \BSP Baseline, \MPIAUXCC:} We also implemented our own \MPI baseline, \MPIAUXCC. It uses an additional data structure to minimize worst-case inter-processor communication volume per iteration. It follows a similar approach to distributed label propagation in Slota et al.~\cite{slota16}. 
To minimize message volume, vertices with remote neighbors, or \textit{interface vertices}, send their information only once per destination processor. 
Prior to computation, the send list of such vertices and offsets for the \MPI \MTOM communication is initialized and exchanged to create an auxiliary data structure that maps the received data to local indices. 
Only the information for the interface vertices is communicated during computation, and the auxiliary data structure is retained to reduce communication overhead. 
However, the communication volume becomes constant as it still communicates the information of interface vertices that have already converged. 
Once enough vertices converge, the reduced communication volume justifies rebuilding the send and receive buffers for each \MTOM.
\subsubsection{Breadth-First Traversal}
We use direction-optimizing \BFS~\cite{diroptcombblas} in CombBLAS as our \BFS baseline.
To compare \MMRBFT against a purely \BSP version of the same top-down \BFT algorithm, we built an \MPI baseline (\MPIAUXBFT) using strategies similar to \MPIAUXCC.
\subsubsection{\KCORE Decomposition}
The only open-source distributed-memory \KD implementation is from Slota et al.~\cite{slota16}.
However, we excluded it from our experiments because its outputs were incorrect beyond a single node.
We were unable to compare against \KD algorithm of \GluonAsync; It does not perform a full core-decomposition of input graph, and instead only generates the number of input vertices that have coreness $\geq k$ for a given input $k$.

\textbf{Our \BSP Baseline, \MPIKD:}
We implemented an efficient \MPI-based version of Montresor et al.'s distributed-memory \KCORE algorithm~\cite{kcore}, using it as the main \BSP baseline for \KD.
Achieving high performance depends on avoiding the communication of unchanged core estimates, particularly since convergence can require up to $3k$ iterations on large graphs, making the \MPIAUXCC approach infeasible for \KD.
\subsection{\kmer Counting Experiments}
\begin{figure}[!ht] 
    \centering 
    \includegraphics[width=0.42\textwidth]{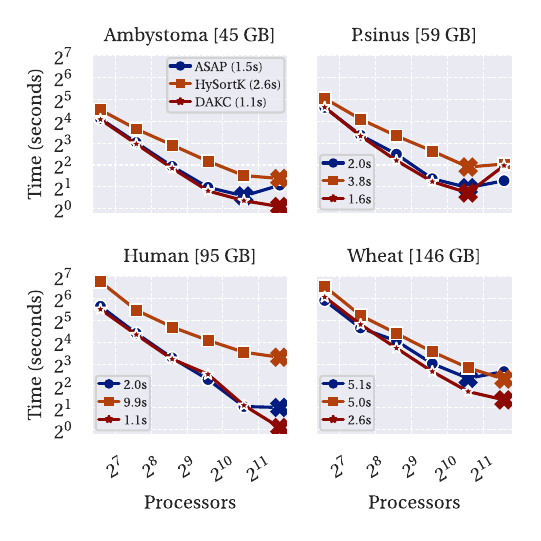} 
    \caption{\KC ($k=31$) \StS on real genomes using up to 128 nodes / 3072 processors of \Phoenix.} \label{fig:kmer-phoenix}
\end{figure}

\Cref{fig:kmer-phoenix} shows \StS performance of \MMRKC against the two baselines on \Phoenix.
\MMRKC is 1.3--5.6$\times$ faster than \HySortK with a geometric mean speedup of $2\times$ prior to reaching its \StS limit.
Among the three algorithms, \DAKC attains the lowest runtime overall.
However, \MMRKC, despite its considerably simpler design, achieves on average $90\%$ of \DAKC's performance, showing the strength of our asynchronous primitive against a purpose-built system.
\begin{figure*}[htb] 
    \centering 
    \includegraphics[width=\textwidth]{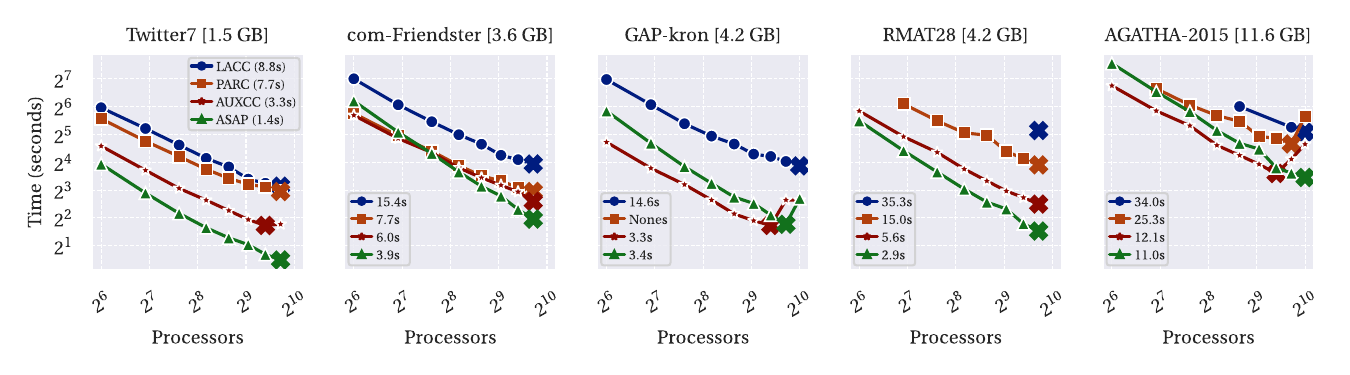} 
    \caption{\CC \StS on real and synthetic graphs on \Phoenix. \ParConnect (PARC) shows `segfault' on GAP-kron and \LACC shows \OOM error on RMAT30 and AGATHA-2015.} \label{fig:cc-phoenix} 
    \label{fig:phoenixsse}
\end{figure*}
\begin{figure}[htb] 
    \centering 
    \includegraphics[width=0.48\textwidth]{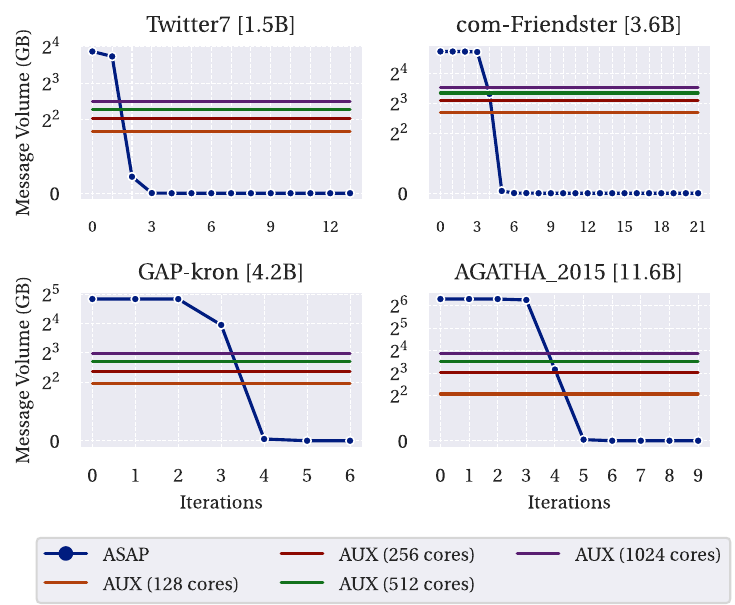} 
    \caption{Communication volume in each iteration of \CC on four real graphs. \smtextsf{Twitter7} and \smtextsf{com-Friendster} show signs of early termination thanks to fine-grained messaging in \MMRCC. \smtextsf{AGATHA-2015} and \smtextsf{GAP-kron} need more iterations before most vertices can terminate early.}
    \label{fig:msgvol} 
\end{figure}
\begin{figure}[htb]
    \centering
    \includegraphics[width=0.48\textwidth]{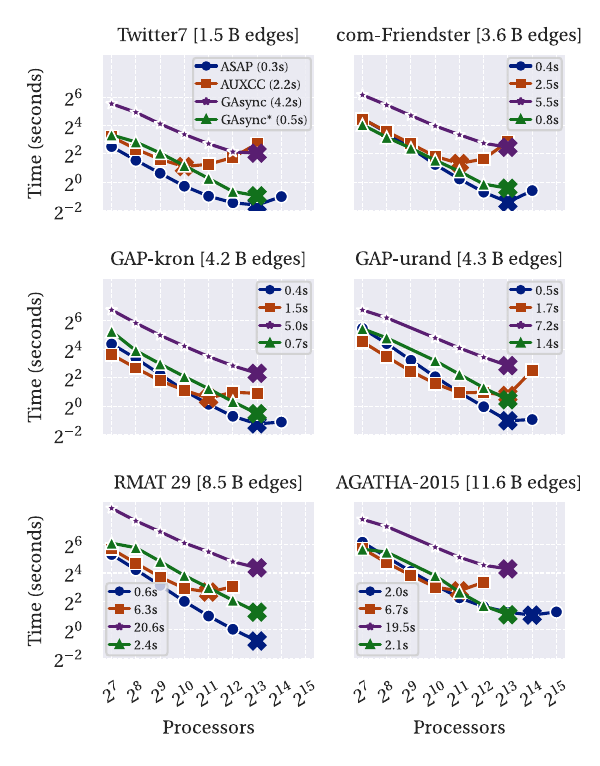}
    \caption{\CC \StS of \MMRCC on real and synthetic graphs using up to 512 nodes of \Perlmutter.
    \GA and \GAstar denote GluonAsync's end-to-end and \CC-only runtimes.}
    \label{fig:CCStrongPmt}
\end{figure}
\subsection{Connected Components Experiments}
\subsubsection{\SSE on \Phoenix}
%

\begin{table}
\centering
\caption{Performance on Hyperlink-2012 on \Perlmutter}
\small
\renewcommand{\arraystretch}{0.9}
\setlength{\tabcolsep}{3pt}
\begin{tabular*}{\linewidth}{@{\extracolsep{\fill}}rccrcc@{}}
    \toprule
    Procs   &  Partitioning  & \MPIKD                & \MMRKCORE           & \MMRBFT            & \MMRCC               \\  
    \midrule 
    \num{4096}  & \qty{60.9}{\second}  & \OOM                & $10.2$ min          & $70.5$ s          & $46.6$ s             \\    
    \num{8192}  & \qty{32.4}{\second}  & $\mathbf{14.2}$ min & $\mathbf{8.3}$ min  & $47.1$ s          & $\mathbf{29.1}$ s    \\
    \num{16384} & \qty{32.5}{\second}  & $18$ min            & $9.5$ min           & $\mathbf{44.4}$ s & $30.1$  s            \\
    \bottomrule
\end{tabular*}
\label{tab:hyperlink_perf}
\end{table}
\Cref{fig:phoenixsse} shows \StS performance of \MMRCC against the three baselines on \Phoenix.
The number of CPU cores is chosen to accommodate a restriction in both \LACC and \ParConnect, a square number of processes.
We use up to \num{1024} CPU cores of \Phoenix, since the baselines show highly unpredictable performance beyond that.  
The geometric-mean (max) speedup of \MMRCC is 3.6$\times$ (12.3$\times$) over \LACC, 2.7$\times$ (5.5$\times$) over \ParConnect, and 1.2$\times$ (2.4$\times$) over \MPIAUXCC.
\subsubsection{Communication Volume Analysis}
On certain graphs, \MPIAUXCC outperforms \MMRCC at small process counts per~\Cref{fig:phoenixsse} and explained by \Cref{fig:msgvol}. 
\MPIAUXCC uses an auxiliary data structure
to bound the communication volume per iteration of \CC to the number of interface vertices rather than the number of edges as in \MMRCC.
This elegant approach saves communication volume in the \emph{first few iterations} of \CC.
However, \MMRCC's fine-grained communication enables it to \emph{not} send messages for unpromising edges in \emph{subsequent iterations}, a technique not possible in \MPIAUXCC.
For AGATHA-2015 and GAP-kron, \MMRCC cannot stop communicating unpromising edges fast enough and becomes slower than \MPIAUXCC.
But the number of interface vertices grows with the number of processes.
This increases \MPIAUXCC's communication volume, making it slower than \MMRCC. 
%
%
\subsubsection{\SSE on \Perlmutter}
\Cref{fig:CCStrongPmt} demonstrates \StS results of \MMRCC against \MPIAUXCC and \GluonAsync on \Perlmutter using up to $512$ nodes.
\MMRCC scales up to $256$ nodes ($16$k cores), beyond which communication overhead dominates as the time-to-solution becomes negligible.
Expensive graph partitioning of \GluonAsync resulted in its end-to-end time (\GA) $8.75\times$ slower than that of \MMRCC. 
This partitioning in \GluonAsync provides no measurable benefit over \MMRCC across all six graphs.
Geometric mean of speedup of \MMRCC over \MPIAUXCC and \GAstar across all collected datapoints is $1.75\times$ and $1.8\times$ respectively.
\MPIAUXCC, consistent with our analysis, performs competitively at small scale on expected graphs (AGATHA-2015, GAP-kron), but reaches its strong scaling limit at around $32$ nodes / $2048$ CPU cores due to an increase in the number of interface vertices, further verifying our analysis from~\cref{fig:msgvol}.
Up to $32$ nodes of \Perlmutter, \MPIAUXCC is $1.48\times$ faster than \GAstar, showing our optimized \MPI baseline beats bulk-asynchronous \GluonAsync.
%
%
%
%
\begin{figure}[htb] 
    \centering 
    \includegraphics[width=0.7\columnwidth]{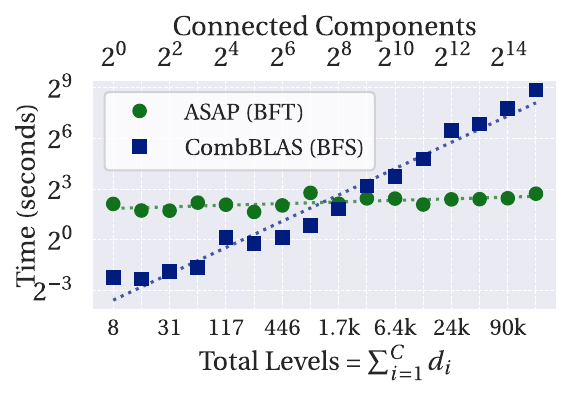} 
    \caption{\BFT scaling experiments against number of connected components on 64 nodes/1536 cores of \Phoenix} \label{fig:bfsvcc} 
\end{figure}
\begin{figure}[htb] 
    \centering \includegraphics[width=0.7\columnwidth]{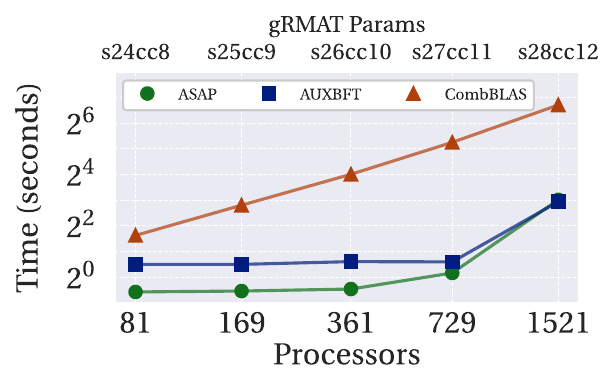} 
    \caption{BFT \WkS experiments against number of connected components and \GRMAT scale on \Phoenix. 
    } 
    \label{fig:bfs-weak-phx-2} 
\end{figure}
%
%
\subsection{Breadth First Traversal Experiments}
\subsubsection{Direction-Optimizing BFS vs \MMRBFT}
\Cref{fig:bfsvcc} compares direction-optimizing \BFS in CombBLAS against \MMRBFT.
The inputs are synthetic \GRMAT graphs with tunable number of components, and the machine is \num{1536} CPU-cores of \Phoenix.
The observed results are consistent with the runtime analysis in~\cref{eq:bft,eq:bfs}.
When the number of connected components is $\leq 2^7$, \BFS has lower communication volume and is faster. 
However, it synchronizes more when the input graphs are highly disjoint.
For graphs with $2^{15}$ components ($\ll 2^{30}$ components in \wdc), \MMRBFT outperforms CombBLAS by $\approx70\times$.

\subsubsection{\WSE}
In the \WkS experiment on \Phoenix (\Cref{fig:bfs-weak-phx-2}), we proportionally increase the number of connected components with the processor count, keeping each component's size constant.
As expected, direction-optimizing \BFS in CombBLAS fails to scale as the number of connected components grows with the processors.
Both \MMRBFT and \MPIAUXBFT maintain efficiency up to 700 cores.
\MMRBFT achieves $2\times$ and $17\times$ average speedup over \MPIAUXBFT and CombBLAS respectively.
%
\subsubsection{Limitations of \GRMAT:}
We use synthetic \GRMAT graphs to control the number of components, which is a key variable for the experiments in \Cref{fig:bfsvcc,fig:bfs-weak-phx-2}.
Real-world social networks rarely have the uniform component size distribution of \GRMAT and instead show an exponential decay in component sizes~\cite{wdc}.
However, even smaller components within large graphs (i.e. \wdc) are non-trivial and need many synchronizations under direction-optimizing \BFS, which top-down \BFT avoids.
\subsubsection{\SSE}
The \StS of \MMRBFT and \MPIAUXBFT on real-world graphs (up to 16k CPU cores of \Perlmutter) closely resembles that of \MMRCC and \MPIAUXCC~(\Cref{fig:CCStrongPmt}) and is omitted for space.
\begin{figure}[!ht] 
    \centering 
    \includegraphics[width=0.48\textwidth]{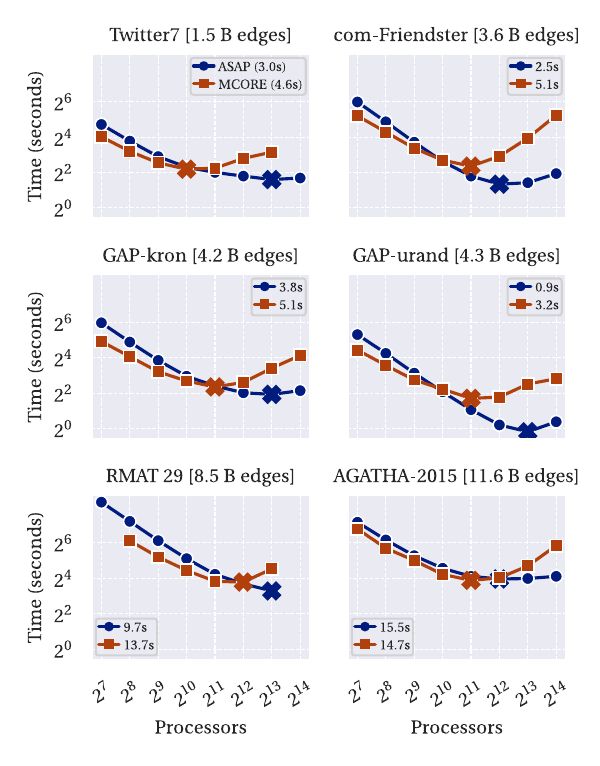} 
    \caption{\KD strong scaling experiments on \Perlmutter.} \label{fig:kcore-perlmutter}
\end{figure}
\begin{figure}[!h] 
    \centering \includegraphics[width=0.6\columnwidth]{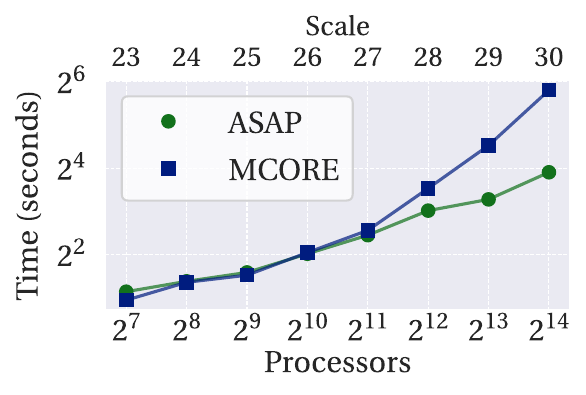} 
    \caption{\KD \WkS experiments on \Perlmutter.} 
    \label{fig:kcore-weak-pmt} 
\end{figure}
\subsection{\KCORE Decomposition Experiments}
\subsubsection{\SSE}
We run \KD on all graphs for $k \leq 11{,}000$ to fully decompose them, requiring many iterations to converge and making \KD a latency-bound workload to stress-test \MMR against a strong \MPI baseline (\MPIKD).
\MPIKD matches or beats \MMRKCORE at low core counts, but \MMRKCORE can outperform it at larger scales, often reaching a faster time-to-solution.
On average, \MMRKCORE is $3.7\times$ faster than \MPIKD across all inputs. 
On hyperlink2012~(\cref{tab:hyperlink_perf}), the largest instance, \MMRKCORE is $1.6\times$ faster than \MPIKD on 64 nodes/8k cores of \Perlmutter.
%
%

\subsection{Experiments on \wdc}
\wdc is the largest publicly available web-crawl graph (3.5B vertices, 129B edges).
The performance of \MMR-based algorithms on it appear in \cref{tab:hyperlink_perf}.
The observed slowdown of both \MPIKD and \MMRKCORE at 8k cores is unsurprising given the complete core decomposition requires $\approx 3k$ iterations, adding extra overhead at that scale.
We were unable to run \MPIAUXBFT, \MPIAUXCC, \GluonAsync and CombBLAS, as their preprocessing costs are prohibitive at this scale.
%
\subsection{Ablation Studies}
\begin{figure}[h]
    \raggedright
    \hspace{0.05\textwidth}\includegraphics[width=0.35\textwidth]{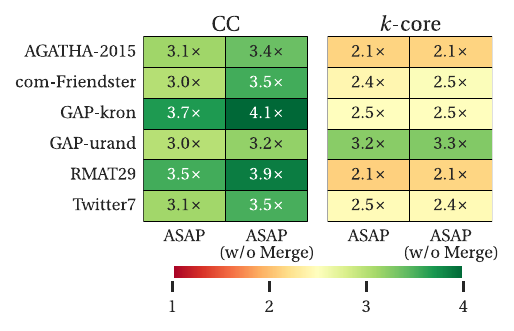}
    \caption{\MMR ablation study showing speedup over HClib on sparse graphs using 16 nodes / 384 processors of \Phoenix}
    \label{fig:ablation-graph}
\end{figure}

\Cref{fig:ablation-graph} shows \MMR results in $2.1\times - 4.1\times$ speedup over implementing those graph algorithms directly on HClib.
Interestingly, on graphs, we observe up to $15\%$ slowdown from the sorting overhead of semantic reduction via \smtextsf{Merge}, relative to \smtextsf{Merge}-unaware \MMR.
This contrasts with the common wisdom in \BSP graph systems like Pregel~\cite{pregel} and MapReduce~\cite{mapreduce} where semantic reduction always helps synchronous collective communication by reducing communication volume.  
%

\begin{figure}[h]
    \centering
    \includegraphics[width=0.34\textwidth]{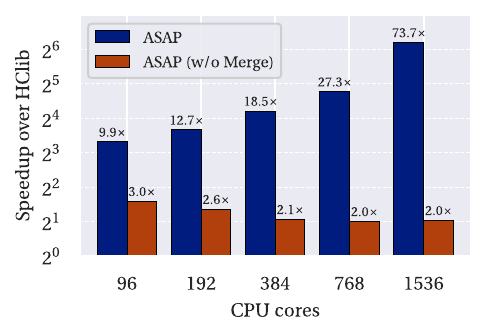}
    \caption{\MMR ablation study on human genome using up to 64 nodes / 1536 processors of \Phoenix.}
    \label{fig:ablation-genome}
\end{figure}

\smtextsf{Merge}'s primary benefits arise from mitigating communication load-imbalance on heavily skewed inputs, like the human genome, known for highly repetitive DNA segments~\cite{hipmer}. For such datasets, \cref{fig:ablation-genome} shows \MMR is up to $73.7\times$ faster than vanilla HClib, and $37\times$ faster than \smtextsf{Merge} unaware \MMR.

\subsection{Parameter Tuning}
\begin{figure}[h]
    \centering
    \includegraphics[width=0.27\textwidth]{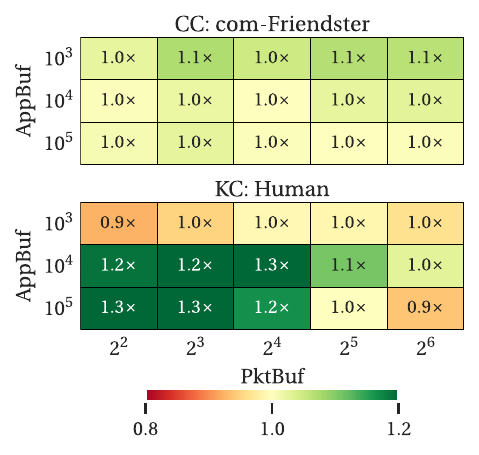}
    \caption{Speedup possible from different  \smtextsf{AppBuf} ($B_1$) and \smtextsf{PktBuf} ($B_2$) configurations w.r.t. default configurations. Experiments performed using 16 nodes / 384 processors of \Phoenix}
    \label{fig:param-sweep}
\end{figure}

\MMR has two tunable parameters, \smtextsf{AppBuf} length $B_1$ and \smtextsf{PktBuf} length $B_2$, which we fix to $10^5$ and $2^5$ for \emph{all four} applications, avoiding per application, per system tuning.
We chose the defaults analytically to reduce the Conveyors library's packet overhead and leave ample window to opportunistically combine similar messages before sending them.
\Cref{fig:param-sweep} shows the best parameters depend on target workload.
Tuning can yield up to $10\%$ speedup in connected components and $30\%$ in \kmer counting. 
Using defaults keeps our performance numbers realistic, not optimistic. Autotuning is future work.
\section{Related Work} \label{related-work}
\textbf{Genomics: } 
Distributed-memory \kmer counting follows two main approaches: (1) sorting-based~\cite{kmer,hysortk,pakman} and (2) hash-table-based~\cite{hipmer,metahipmer,kmerindsc18}.
We adopt the sorting-based approach in \MMRKC to align with \SOTA baselines and isolate the performance benefit of \MMR over nonblocking collectives.
\textbf{Graphs: } 
Synchronous graph processing systems like Pregel~\cite{pregel} employ a global barrier to ensure all updates from the previous iteration are available to every vertex before the next round. 
Asynchronous systems~\cite{syncasync} maintain a global queue to dynamically schedule vertex computations, allowing each vertex to use the latest state of its neighbors without a global barrier.
The asynchronous strategy performs better for algorithms with asymmetric convergence, where most vertices converge quickly and only a few require more iterations~\cite{syncasync}. 
However, such algorithms need fine-grained atomic updates on distributed data structures, limiting message aggregation that amortizes network costs. 
%
\MMR-based algorithms combine the strengths of both paradigms.
\MMR achieves scalability via message ``combination'' akin to synchronous methods, while efficiently handling asymmetric convergence by transmitting data only from active vertices, and overlapping communication and computation via one-sided communication.
\textbf{GPU Acceleration: }
How GPUs benefit our target applications remains unclear.
Li and Guidi~\cite{hysortk} showed their CPU-based distributed-memory \kmer counter was faster and more scalable than their GPU baseline.
Slota~\cite{slota25} scaled distributed graph algorithms on large GPU clusters. 
However, their evaluation omits the high iteration counts we stress-test, leaving the question open.
\section{Conclusions and Future Work} \label{future-work}
For workloads fitting its \MTOM pattern, \MMR provides a simple, flexible abstraction implementable with one-sided communication, achieving aggressive computation--communication overlap.
Its modular interface allows myriad ways to implement application-specific logic, isolating concerns such as aggregation versus computation, while letting the implementation finely fuse computation and communication.

Nevertheless, \MMR can still be significantly improved.
(1) 
Other backend runtimes (e.g., Grappa~\cite{grappa}, UPC++~\cite{zheng2014upc++}, and Charm++~\cite{charm++}), optimizations, and near-network processing could yield significant gains, per a recent survey~\cite{async_runtime_survey}.
(2) 
\MMR is optimized for put-style irregular algorithms.
While extensions for get-based algorithms are possible, they would benefit from application-specific message aggregation and compaction on both requests and responses, requiring a refined \MMR interface. 
(3)
The current implementation exploits multicore parallelism by converting intra-node messages into \textsf{memcpy} calls.
Integrating user-facing multithreading support with asynchronous communication is ongoing research~\cite{lci}.

\section {AI Acknowledgment}
Claude~\cite{claude2026} was used solely for minor language polishing.
Old-fashioned human labor reviewed and edited all AI-assisted text and all scientific content, results, analysis, and references.
The authors assume full responsibility for this paper's contents.
\section{Acknowledgement}
This research is based in part upon work supported by the Office of the Director of National Intelligence (ODNI), Intelligence Advanced Research Projects Activity (IARPA), through the Advanced Graphical Intelligence Logical Computing Environment (AGILE) research program, administered under Army Research Office (ARO) contract number W911NF22C0083, and by the National Science Foundation (NSF) under award number 2316176. The views and conclusions contained herein are those of the authors and should not be interpreted as necessarily representing the official policies or endorsements, either expressed or implied, of the ODNI, IARPA, NSF, or the U.S. Government.
%
\balance
\bibliographystyle{IEEEtran}
\bibliography{b}
\end{document}